\documentclass[11pt, a4paper]{article}

\usepackage[margin=2.5cm]{geometry} 
\usepackage{authblk}
\usepackage{amsmath}
\usepackage{booktabs} 
\usepackage{graphicx} 
\usepackage{subcaption} 
\usepackage{makecell} 
\usepackage[version=4]{mhchem} 
\usepackage[hidelinks]{hyperref} 

\title{Search for a Stable Traveling Fission Wave in Uranium Dicarbide in the Soft Fast Neutron Spectrum}

\author{M. R. Shcherbyna}
\author{K. O. Shcherbyna}
\author{V. O. Tarasov\thanks{Corresponding author. E-mail address: \href{mailto:vtarasov@ukr.net}{vtarasov@ukr.net}}}
\author{S. I. Kosenko}
\author{S. A. Chernezhenko}
\affil{\textit{Odesa Polytechnic National University, Odesa, Ukraine}}

\date{}

\begin{document}
	
	\maketitle
	
	\begin{abstract}
		Previous studies established the viability of epithermal breed-and-burn regimes in a uranium dicarbide medium \cite{Shcherbyna2024}. This research investigates the propagation of a fission wave in uranium dicarbide in the soft fast neutron spectrum (20--50~keV) using a one-group neutron diffusion model coupled with nuclide balance equations. By evaluating a soft fast neutron spectrum within a finite cylindrical geometry, this study identifies the key parameters for reactor ignition and confirms that this targeted energy successfully sustains a stable, traveling wave. Furthermore, following recent analytical proposals for a soft fast spectrum experimental reactor \cite{Tarasov2026}, this computational modeling addresses the need to rigorously validate the traveling wave burn criterion beyond previously relied-upon approximate equilibrium concentrations \cite{Rusov2015_ProgNucl}.
	\end{abstract}
	
	\section{Introduction}
	
	The traveling wave reactor (TWR) represents an advanced nuclear architecture designed to sustain a continuous breed-and-burn regime. By converting fertile isotopes into fissile material \textit{in situ}, TWRs offer significant advantages in fuel utilization and radioactive waste reduction compared to conventional light-water reactors.
	
	Early TWR research focused entirely on fast neutrons ($\sim 1$~MeV) because they easily satisfy neutron economy criteria. However, these hard fast neutrons cause severe radiation damage to structural materials (characterized by high displacements per atom, or DPA), making them unfeasible for long-term operation.
	
	To address this material damage problem, recent efforts have explored wave propagation at lower energy levels. In our previous work, we demonstrated that a self-sustaining fission wave is possible in an epithermal spectrum using a uranium dicarbide medium \cite{Shcherbyna2024}.
	
	While the epithermal regime successfully mitigates structural degradation, the 50~keV "soft fast" spectrum provides an optimal balance. It offers a superior neutron economy compared to epithermal neutrons, while still avoiding the catastrophic structural damage associated with $\sim 1$~MeV fast spectra. Consequently, the objective of this paper is to identify the precise kinetic parameters and external source requirements necessary to ignite and stabilize a traveling fission wave at this specific energy level.
	
	The relevance of conducting such studies after the publication of the work by Tarasov et al. \cite{Tarasov2026} is determined by the need to confirm, using computer modeling, the feasibility of implementing the traveling wave mode of neutron-nuclear fission in uranium dicarbide using moderated neutrons with a softened neutron spectrum. The work \cite{Tarasov2026} published a basic design diagram of an experimental nuclear reactor operating in the traveling wave mode of neutron-nuclear fission in uranium dicarbide using neutrons with a softened fast neutron spectrum. This solves the problem of radiation resistance of the structural materials of the core of reactors operating in the traveling wave mode of neutron-nuclear fission in the fuel of the uranium fuel cycle on fast neutrons \cite{Rusov2015_SciTech}. However, in the work \cite{Tarasov2026}, the authors substantiated the possibility of implementing the mode of a traveling wave of neutron-nuclear fission in uranium dicarbide on neutrons with a softened fast neutron spectrum based on the results of studies on the fulfillment of the wave burning criterion, which is based on approximate expressions for the equilibrium and critical concentrations for plutonium-239 \cite{Rusov2015_ProgNucl}.
	
	\section{Model}
	
	\subsection{Governing Equations} 
	
	Following the framework established in our previous work \cite{Shcherbyna2024}, we model the reactor kinetics using a non-stationary, one-group neutron diffusion equation coupled with a set of isotopic depletion and breeding equations. Assuming azimuthal symmetry, the spatiotemporal evolution of the neutron flux $\phi$ in cylindrical coordinates is governed by: 
	\begin{equation} 
		\label{eq:diffusion} 
		\frac{1}{v}\frac{\partial\phi}{\partial t} = D \left[ \frac{1}{r}\frac{\partial}{\partial r}\left(r\frac{\partial \phi}{\partial r}\right) + \frac{\partial^2 \phi}{\partial z^2} \right] - \Sigma_{\mathrm{a}}\phi + \sum_i \nu_i\Sigma_{\mathrm{f},i}\phi + S, 
	\end{equation} 
	where $v$ is the neutron velocity, $D$ is the constant neutron diffusion coefficient, $\Sigma_{\mathrm{a}}$ is the macroscopic absorption cross-section, $\Sigma_{\mathrm{f},i}$ is the macroscopic fission cross-section for isotope $i$, $\nu_i$ is the average neutron yield per fission for isotope $i$, and $S$ represents the external starter source required for ignition.
	
	The isotopic evolution---accounting for initial fissile depletion, fertile transmutation, and intermediate radioactive decay---is described by the following coupled system of differential equations:
	\begin{subequations}
		\label{eq:nuclides}
		\begin{align}
			\frac{\partial U_{235}}{\partial t} &= -U_{235}\sigma_{\mathrm{a},U_{235}}\phi, \label{eq:u235} \\[1ex]
			\frac{\partial U_{238}}{\partial t} &= -U_{238}\sigma_{\mathrm{a},U_{238}}\phi, \label{eq:u238} \\[1ex]
			\frac{\partial U_{239}}{\partial t} &= U_{238}\sigma_{\mathrm{c},U_{238}}\phi - (\lambda_{U_{239}} + \sigma_{\mathrm{a},U_{239}}\phi)U_{239}, \label{eq:u239} \\[1ex]
			\frac{\partial Np_{239}}{\partial t} &= \lambda_{U_{239}}U_{239} - (\lambda_{Np_{239}} + \sigma_{\mathrm{a},Np_{239}}\phi)Np_{239}, \label{eq:np239} \\[1ex]
			\frac{\partial Pu_{239}}{\partial t} &= \lambda_{Np_{239}}Np_{239} - Pu_{239}\sigma_{\mathrm{a},Pu_{239}}\phi, \label{eq:pu239}
		\end{align}
	\end{subequations}
	where $U_{235}$, $U_{238}$, $U_{239}$, $Np_{239}$, and $Pu_{239}$ represent the number densities of the respective isotopes. The isotopic evolution modeled in System~\eqref{eq:nuclides} mathematically represents the continuous breed-and-burn transmutation chain:
	\begin{equation}
		\label{eq:reaction_chain}
		\ce{^{238}U + n -> ^{239}U ->[\beta^-] ^{239}Np ->[\beta^-] ^{239}Pu}
	\end{equation}
	Within this chain and the simulated core, the key heavy isotopes fulfill the following distinct roles:
	\begin{itemize}
		\item \textbf{Uranium-235 (\ce{^{235}U}):} Serves as the initial localized fissile driver required to ignite the subcritical medium and establish the starting neutron flux.
		\item \textbf{Uranium-238 (\ce{^{238}U}):} Forms the primary fertile bulk matrix. It acts strictly as a neutron absorber to initiate the breeding chain, rather than contributing directly to power generation.
		\item \textbf{Plutonium-239 (\ce{^{239}Pu}):} Acts as the primary bred fissile fuel. Its notably high average neutron yield per fission ($\nu$) is the critical parameter responsible for establishing a positive neutron economy to propel the traveling wave forward.
	\end{itemize}
	
	The terms $\sigma_{\mathrm{a}}$ and $\sigma_{\mathrm{c}}$ correspond to the microscopic absorption and capture cross-sections evaluated at 50~keV, while $\lambda_{U_{239}}$ and $\lambda_{Np_{239}}$ are the radioactive decay constants for \ce{^{239}U} and \ce{^{239}Np}, respectively. It should be noted that delayed neutron precursors are not explicitly modeled in this governing system. The minor contribution of delayed neutrons is inherently accounted for by utilizing the total average neutron yield per fission ($\nu_i$) in Equation~\eqref{eq:diffusion}. Furthermore, because the macroscopic nuclear burning process of a traveling wave reactor is exceptionally slow---propagating on the order of ${\sim}1\text{ cm/day}$---the transient delay introduced by precursor decay (typically measured in seconds to minutes) is kinetically negligible relative to the long-term spatiotemporal evolution of the core.
	
	\subsection{Neutron Diffusion Coefficient at 50~keV}
	
	For the monoenergetic simulation of fast neutrons (at 50~keV) in uranium dicarbide (\ce{UC2}), a constant neutron diffusion coefficient ($D$) of 0.58~cm is utilized. This value is derived using one-group diffusion theory and assumes a solid \ce{UC2} matrix composed primarily of U-238.
	
	The neutron diffusion coefficient is inversely proportional to the macroscopic transport cross section ($\Sigma_{\mathrm{tr}}$) of the material, defined by the relationship:
	\begin{equation}
		D = \frac{1}{3\Sigma_{\mathrm{tr}}}.
	\end{equation}
	
	In a composite medium like \ce{UC2}, the overall macroscopic transport cross section is the linear combination of the transport properties of its constituent isotopes, Uranium and Carbon:
	\begin{equation}
		\Sigma_{\mathrm{tr}} = N_{\mathrm{U}} \sigma_{\mathrm{tr},\mathrm{U}} + N_{\mathrm{C}} \sigma_{\mathrm{tr},\mathrm{C}}.
	\end{equation}
	
	Assuming a theoretical density for U-238 based \ce{UC2} of 11.28~g/cm$^3$ and a molar mass of 262.07~g/mol, the molecular number density is approximately $0.0259~(\text{barn}\cdot\text{cm})^{-1}$. The number densities and microscopic transport cross-sections evaluated at 50~keV are summarized in Table~\ref{tab:cross_sections}.
	
	\begin{table}[htpb]
		\centering
		\caption{Number densities and microscopic transport cross-sections for U-238 and C-12 evaluated at 50~keV.}
		\label{tab:cross_sections}
		\begin{tabular}{lcc}
			\toprule
			\textbf{Parameter} & \textbf{Uranium-238 (\ce{^{238}U})} & \textbf{Carbon-12 (\ce{^{12}C})} \\
			\midrule
			\textbf{Number Density}, $N$ & $0.0259~(\text{barn}\cdot\text{cm})^{-1}$ & $0.0518~(\text{barn}\cdot\text{cm})^{-1}$ \\
			\textbf{Transport Cross Section}, $\sigma_{\mathrm{tr}}$ & 13.02~barns & 4.54~barns \\
			\bottomrule
		\end{tabular}
	\end{table}
	
	Using these evaluated cross sections, the total macroscopic transport cross section for the \ce{UC2} compound is calculated as:
	\begin{equation}
		\Sigma_{\mathrm{tr}} = 0.0259 \times 13.02 + 0.0518 \times 4.54 = 0.572 \text{ cm}^{-1}.
	\end{equation}
	
	Applying the one-group diffusion definition, the constant diffusion coefficient evaluates to:
	\begin{equation}
		D = \frac{1}{3 \times 0.572 \text{ cm}^{-1}} \approx 0.583 \text{ cm}.
	\end{equation}
	
	\subsection{Effect of the Neutron Diffusion Coefficient on Wave Propagation}
	
	Increasing the neutron diffusion coefficient ($D$) is generally detrimental to the formation and stability of a traveling fission wave. The viability of a breed-and-burn regime relies on a strict spatial neutron economy, where excess neutrons generated in the active burning zone are absorbed by fertile isotopes immediately ahead of the wave front. 
	
	A larger diffusion coefficient directly correlates to a longer neutron migration length. Consequently, a high $D$ allows neutrons to penetrate deeper into the unburned fertile fuel rather than being absorbed locally. This deep penetration hinders the formation of the narrow, highly concentrated breeding region required to achieve localized criticality. Instead of a sharp, dense critical layer advancing through the core, the bred fissile material (e.g., \ce{^{239}Pu}) becomes broadly distributed at subcritical concentrations, ultimately causing the wave to dissipate.
	
	Furthermore, in a finite reactor geometry, an increased diffusion coefficient exacerbates macroscopic neutron leakage. Following Fick's law, a higher $D$ accelerates the transport of neutrons toward the unreflected physical boundaries. As axial and radial leakage increase, the total neutron population available for fertile-to-fissile conversion drops below the required threshold, quenching the chain reaction. 
	
	Therefore, a relatively low diffusion coefficient---such as the 0.58~cm derived for the dense \ce{UC2} medium at 50~keV---is highly advantageous. It tightly confines the fast neutron flux, concentrates the intermediate breeding reactions into a distinct spatial layer, and minimizes boundary leakage, thereby supporting a stable, self-sustaining propagating wave.
	
	\subsection{Initial and Boundary Conditions}
	Neutron leakage is modeled directly at the physical edges of the fuel matrix using a Robin (linear extrapolation) boundary condition, which relates the flux to its spatial gradient:
	\begin{equation}
		\label{eq:robin_general}
		\frac{1}{\phi} \frac{\partial \phi}{\partial n} = -\frac{1}{d},
	\end{equation}
	where $n$ is the outward normal direction and $d$ is the extrapolation distance. The choice of $d$ dictates the steepness of the boundary flux gradient, thereby directly controlling the leakage rate governed by Fick's law of diffusion. 
	
	The extrapolated length is derived from the transport mean free path of the core medium from which the neutrons are escaping ($d \approx 0.71 \lambda_{\mathrm{tr}}$). Boundary flux gradient is governed entirely by the macroscopic transport cross-section of the dense solid uranium dicarbide (\ce{UC2}) fuel matrix ($\Sigma_{\mathrm{tr}} = 0.572 \text{ cm}^{-1}$). This theoretical transport mean free path ($\lambda_{\mathrm{tr}} = 1/\Sigma_{\mathrm{tr}} \approx 1.75\text{ cm}$) yields a calculated extrapolation distance of $d \approx 1.24\text{ cm}$. 
	
	To establish a strictly conservative model, a nominal abstraction of $d = 1\text{ cm}$ is applied. This deliberate reduction steepens the boundary flux gradient, thereby overestimating macroscopic leakage. This conservative approach ensures that the simulation does not artificially trap neutrons near the periphery, preventing false positives for wave ignition and propagation.
	
	For the outer radial boundary ($r = R$) and the top axial boundary ($z = H$), this condition is enforced continuously for $t \ge 0$:
	\begin{equation}
		\label{eq:vacuum_outer}
		\left. \frac{\partial \phi}{\partial r} \right|_{r=R} = -\frac{\phi}{d} \quad \text{and} \quad \left. \frac{\partial \phi}{\partial z} \right|_{z=H} = -\frac{\phi}{d}.
	\end{equation}
	
	To ignite the initially subcritical medium, a constant, prescribed external neutron current of $J_0 = 10^{18} \text{ neutrons}\cdot\text{cm}^{-2}\cdot\text{s}^{-1}$ is injected at the bottom axial boundary ($z = 0$) for a duration of $t_{\mathrm{ign}} = 5\text{ days}$. Afterward, the surface seamlessly transitions to a vacuum boundary condition, subjecting the trailing wave to standard axial leakage:
	\begin{equation}
		\label{eq:ignition_bc}
		\begin{cases}
			-D \left. \frac{\partial \phi}{\partial z} \right|_{z=0} = J_0, & \text{for } 0 \le t \le t_{\mathrm{ign}} \\[1ex]
			\left. \frac{\partial \phi}{\partial z} \right|_{z=0} = \frac{\phi}{d}, & \text{for } t > t_{\mathrm{ign}}.
		\end{cases}
	\end{equation}
	
	\subsection{Microscopic Cross-Sections}
	
	To evaluate the breed-and-burn kinetics, representative one-group nuclear parameters were evaluated for a soft fast neutron spectrum at 50~keV \cite{ref3}. At this characteristic energy, the specific microscopic cross-sections and average neutron yields ($\nu$) govern the transmutation and fission rates of the key heavy isotopes. The evaluated one-group parameters for the primary fissile and fertile isotopes are summarized in Table~\ref{tab:micro_cross_sections}.
	
	\begin{table}[htpb]
		\centering
		\caption{One-group microscopic capture ($\sigma_{\mathrm{c}}$) and fission ($\sigma_{\mathrm{f}}$) cross-sections, alongside average neutron yields ($\nu$), evaluated at 50~keV \cite{ref3}.}
		\label{tab:micro_cross_sections}
		\begin{tabular}{lccc}
			\toprule
			\textbf{Isotope} & \textbf{$\sigma_{\mathrm{f}}$ (barns)} & \textbf{$\sigma_{\mathrm{c}}$ (barns)} & \textbf{$\nu$} \\
			\midrule
			\ce{^{235}U} & 1.86 & 0.57 & 2.43 \\
			\ce{^{238}U} & 0.00 & 0.32 & -- \\
			\ce{^{239}Pu} & 1.55 & 0.356 & 2.90 \\
			\bottomrule
		\end{tabular}
	\end{table}
	
	\section{Results and Discussion}
	
	\subsection{Overview of Simulation Parameters}
	
	To evaluate the impact of core geometry and initial fissile inventory on the viability of a traveling wave reactor, three distinct simulations were conducted over a 365-day period using a discrete numerical time step of 1~minute. All simulations were initialized with a 5-day ignition phase using an external neutron source of $J_0 = 10^{18} \text{ neutrons}\cdot\text{cm}^{-2}\cdot\text{s}^{-1}$. The specific material and geometric configurations for each scenario are summarized in Table~\ref{tab:sim_configs}.
	
	\begin{table}[htpb]
		\centering
		\caption{Configurations for the traveling wave reactor simulations.}
		\label{tab:sim_configs}
		\begin{tabular}{lcc}
			\toprule
			\textbf{Simulation} & \textbf{\ce{^{235}U} Enrichment (\%)} & \textbf{Core Radius (cm)} \\
			\midrule
			1 & 20 & 50 \\
			2 & 20 & 100 \\
			3 & 10 & 100 \\
			\bottomrule
		\end{tabular}
	\end{table}
	
	\subsection{Wave Formation and Propagation Dynamics}
	
\begin{figure}[htpb]
		\centering
		\begin{subfigure}[b]{0.48\textwidth}
			\centering
			\includegraphics[width=\textwidth]{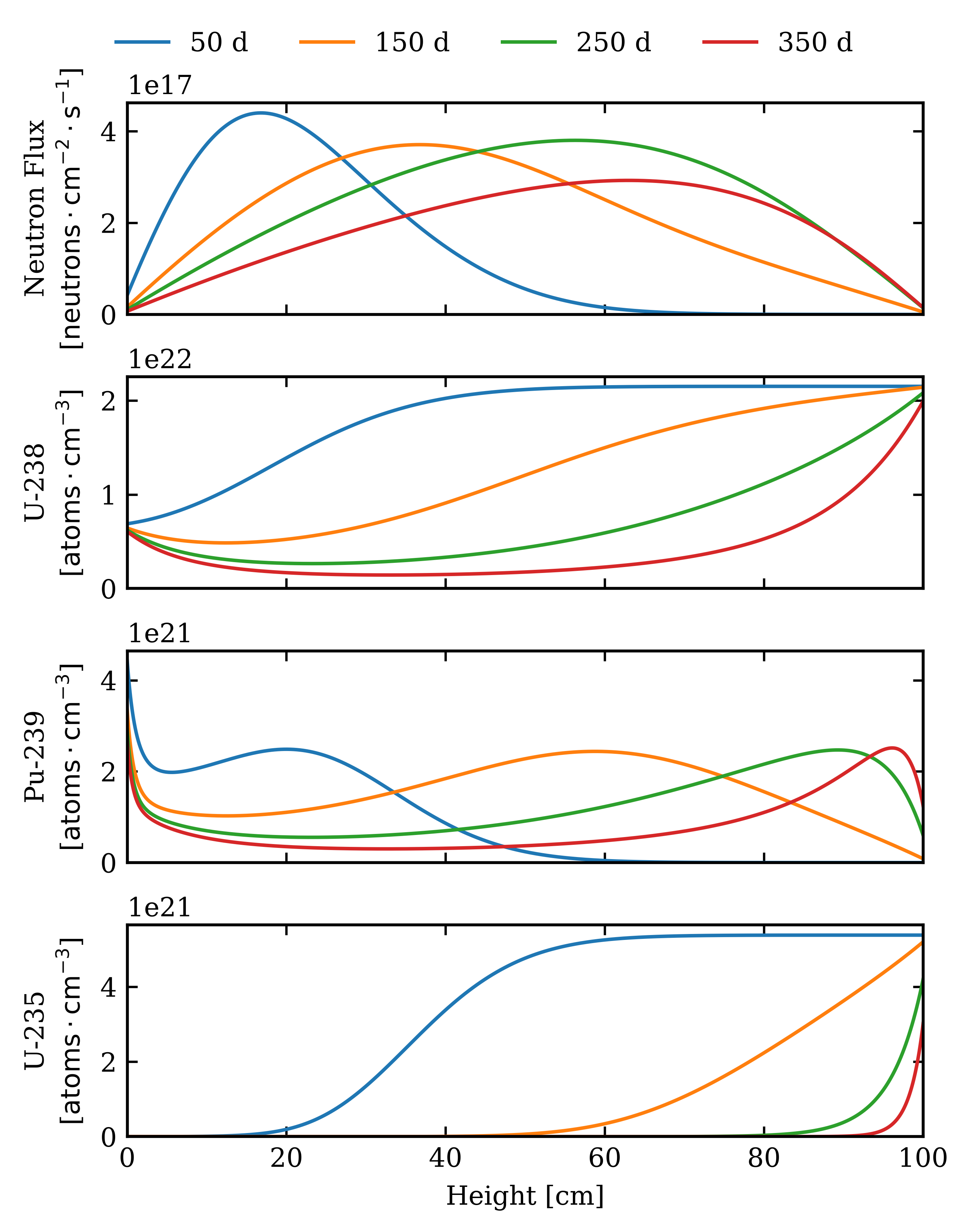}
			\caption{Simulation 1: 20\% \ce{^{235}U}, $R=50$~cm}
			\label{fig:sim1_axial}
		\end{subfigure}
		\hfill
		\begin{subfigure}[b]{0.48\textwidth}
			\centering
			\includegraphics[width=\textwidth]{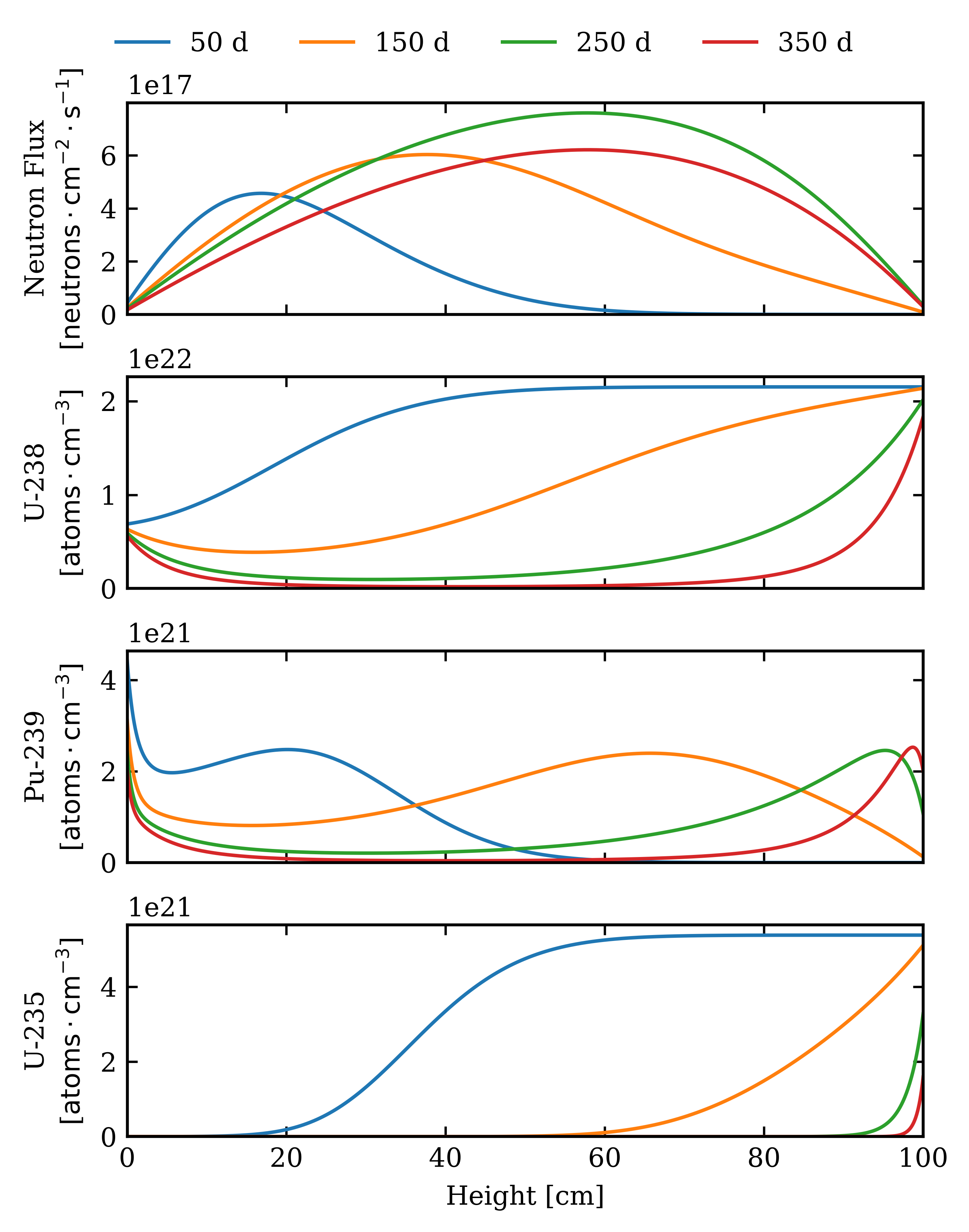}
			\caption{Simulation 2: 20\% \ce{^{235}U}, $R=100$~cm}
			\label{fig:sim2_axial}
		\end{subfigure}
		
		\vspace{0.5cm}
		\begin{subfigure}[b]{0.48\textwidth}
			\centering
			\includegraphics[width=\textwidth]{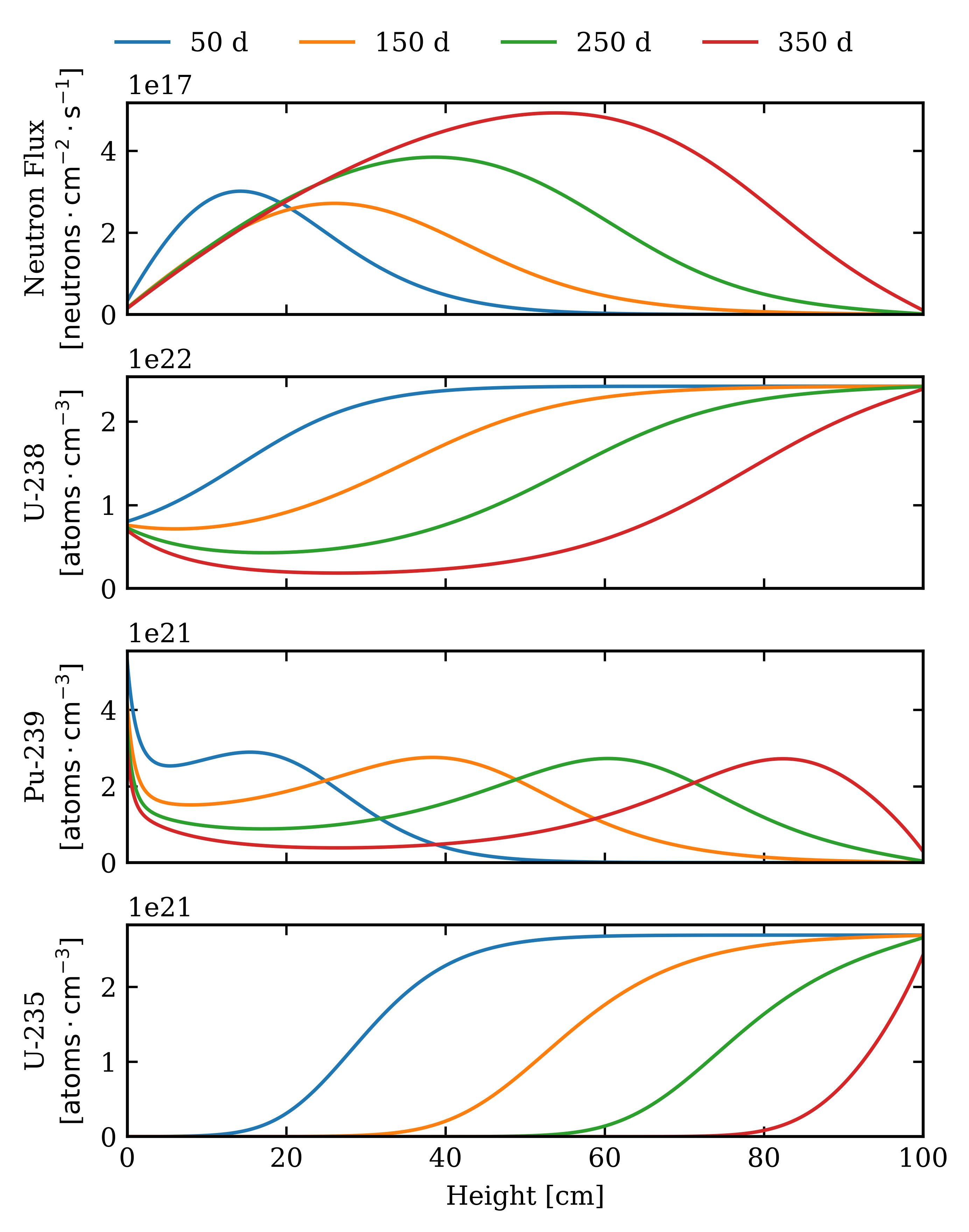}
			\caption{Simulation 3: 10\% \ce{^{235}U}, $R=100$~cm}
			\label{fig:sim3_axial}
		\end{subfigure}
		\caption{Axial distribution of nuclide concentrations showcasing wave propagation speed and burnout for the three simulation scenarios.}
		\label{fig:axial_comparisons}
	\end{figure}

	All three configurations successfully demonstrate the autonomous formation and propagation of a stable fission wave following the 5-day ignition phase. However, core geometry and initial enrichment heavily dictate the transient behavior and propagation speed of the resulting wave (illustrated by the axial profiles in Figure~\ref{fig:axial_comparisons}).
	
	In Simulation 1 ($R=50$~cm), the system enters a steady-state regime after roughly 150 days. It maintains stable operation for approximately 100 days with marginal flux growth, before gradually declining and decelerating after 250 days. The traveling wave in this narrow configuration advances to an axial depth of 60~cm at the 150-day mark.
	
	Expanding the core radius to 100~cm (Simulation 2) significantly improves the overall neutron economy by reducing lateral leakage. The neutron flux exhibits sustained, positive growth from $4 \times 10^{17} \text{ neutrons}\cdot\text{cm}^{-2}\cdot\text{s}^{-1}$ at day 50 to a peak of $7 \times 10^{17} \text{ neutrons}\cdot\text{cm}^{-2}\cdot\text{s}^{-1}$ at day 250, before declining only as the wave approaches the upper physical boundary. This improved economy directly accelerates the wave front, which reaches 70~cm at 150 days.
	
	The robust neutron economy observed in the 100~cm core establishes the feasibility of reducing the initial fissile subsidy. Simulation 3 (10\% enrichment) demonstrates steady flux amplification from $3 \times 10^{17} \text{ neutrons}\cdot\text{cm}^{-2}\cdot\text{s}^{-1}$ at day 50 to nearly $5 \times 10^{17} \text{ neutrons}\cdot\text{cm}^{-2}\cdot\text{s}^{-1}$ by day 350. Because the system relies more heavily on \textit{in-situ} breeding due to the lowered initial \ce{^{235}U} concentration, the propagation velocity is notably slower, reaching an axial depth of only 40~cm at 150 days.
	
	\subsection{Fuel Breeding and Burnout Efficiency}
	
	The transient balance between the \ce{^{235}U} subsidy and bred \ce{^{239}Pu} defines the core's operational efficiency. In Simulation 1, the bred \ce{^{239}Pu} concentration reaches a localized peak of approximately $3 \times 10^{21} \text{ atoms}\cdot\text{cm}^{-3}$, actively replacing the depleting \ce{^{235}U} inventory (which begins at roughly $5 \times 10^{21} \text{ atoms}\cdot\text{cm}^{-3}$). In the trailing region behind the wave front, the residual \ce{^{239}Pu} successfully burns down to $0.5 \times 10^{21} \text{ atoms}\cdot\text{cm}^{-3}$.
	
	The expanded radius of Simulation 2 yields similar peak breeding values but achieves deeper and more complete trailing burnout due to the elevated maximum flux. Most notably, Simulation 3 demonstrates that an initial \ce{^{235}U} density of only $3 \times 10^{21} \text{ atoms}\cdot\text{cm}^{-3}$ is sufficient to generate an identical \ce{^{239}Pu} peak of $3 \times 10^{21} \text{ atoms}\cdot\text{cm}^{-3}$, indicating highly efficient localized fertile-to-fissile conversion.
	
	\subsection{Macroscopic Leakage and Boundary Effects}
	
\begin{figure}[htpb]
		\centering
		
		\begin{subfigure}[b]{0.7\textwidth}
			\centering
			\includegraphics[width=\textwidth]{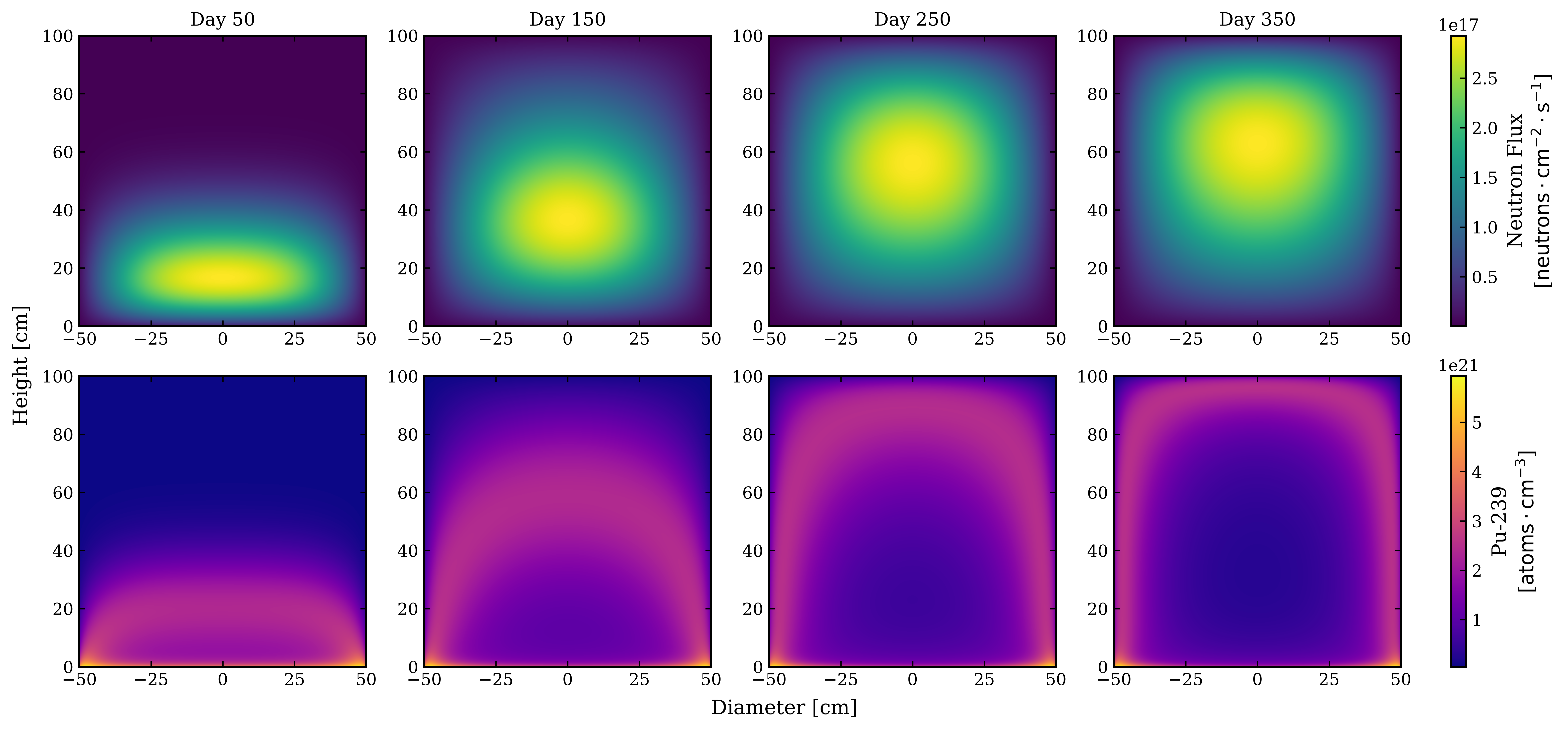}
			\caption{Simulation 1}
			\label{fig:sim1_heatmap}
		\end{subfigure}
		
		\vspace{0.6cm} 
		
		\begin{subfigure}[b]{0.7\textwidth}
			\centering
			\includegraphics[width=\textwidth]{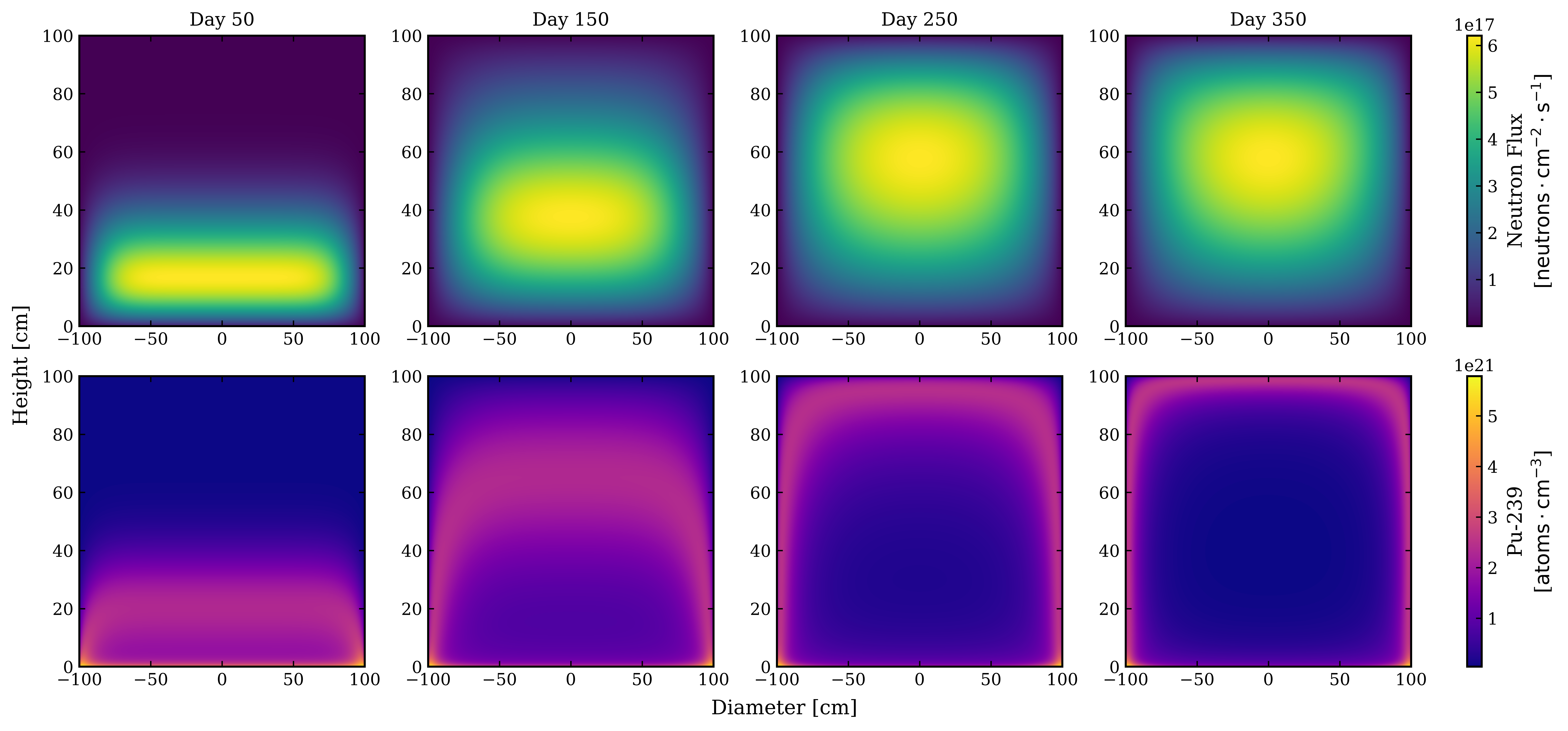}
			\caption{Simulation 2}
			\label{fig:sim2_heatmap}
		\end{subfigure}
		
		\vspace{0.6cm} 
		
		\begin{subfigure}[b]{0.7\textwidth}
			\centering
			\includegraphics[width=\textwidth]{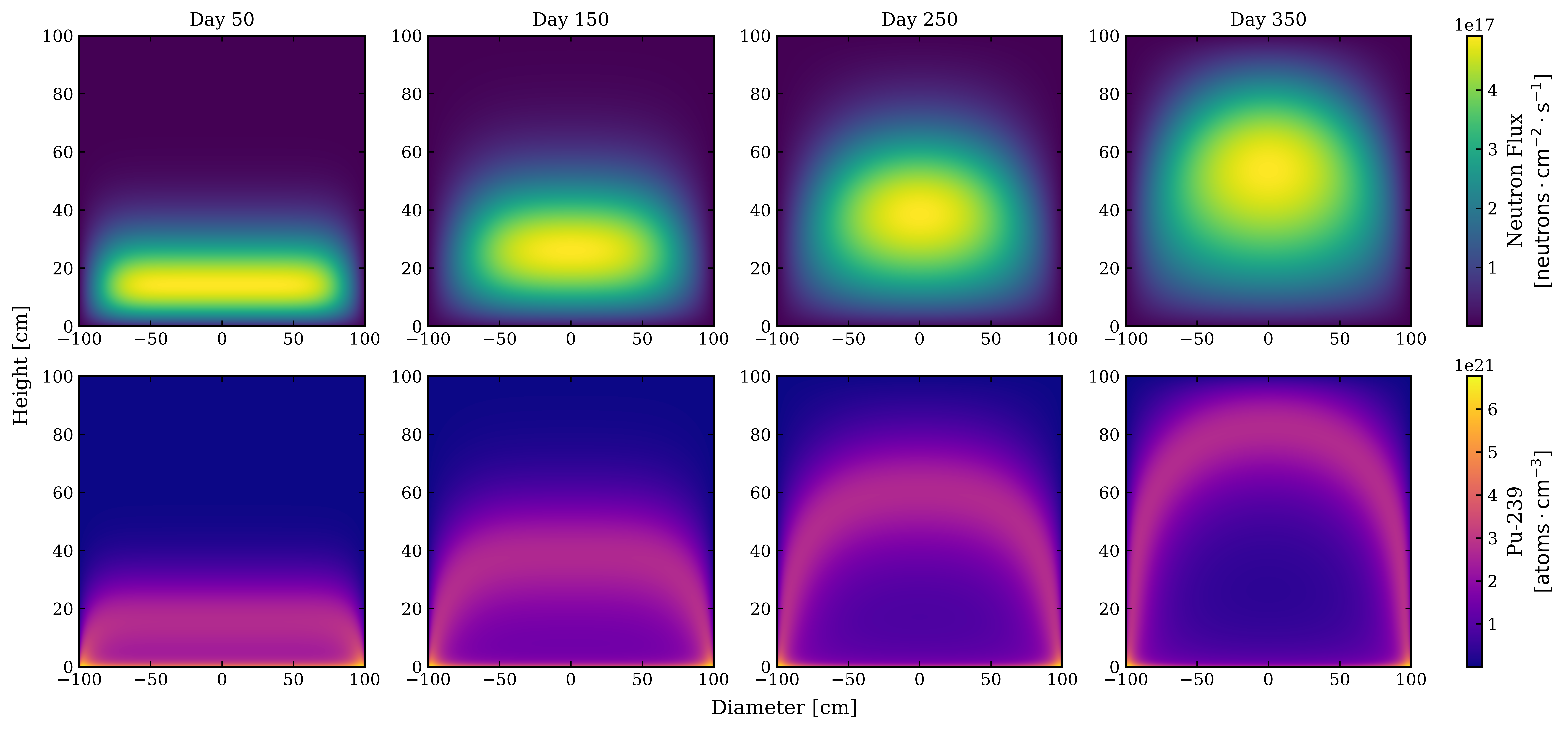}
			\caption{Simulation 3}
			\label{fig:sim3_heatmap}
		\end{subfigure}
		
		\caption{2D spatial heat maps of neutron flux and \ce{^{239}Pu} distribution, illustrating boundary leakage and peripheral plutonium accumulation.}
		\label{fig:heatmap_comparisons}
	\end{figure}

	Analysis of the 2D spatial heat maps (Figure~\ref{fig:heatmap_comparisons}) directly visualizes the macroscopic leakage predicted by the neutron diffusion mechanics. In all configurations, unmitigated neutron escape at the outer radial boundaries results in localized flux depression. 
	
	This suppressed flux critically impedes the deep trailing consumption of bred fuel at the core periphery. While the central radial axis experiences complete burnout, the boundary regions suffer from lower reaction rates, resulting in the steady accumulation of a thin, unburned layer of \ce{^{239}Pu} tracing the outer edges of the reactor.
	
	\clearpage 
	
	\section{Conclusions}
	
	This study confirms the theoretical viability of a self-sustaining traveling fission wave within the 50~keV soft fast neutron spectrum using a uranium dicarbide medium. Through spatiotemporal numerical modeling, we demonstrated that macroscopic spatial leakage dictates the overall neutron economy and the operational stability of the propagating wave.
	
	Expanding the core radius to 100~cm successfully mitigates this boundary leakage. This expansion establishes a robust, positive neutron economy characterized by amplifying flux, a flattened burn front, and deep trailing burnout of bred fissile material. 
	
	Crucially, the enhanced neutron economy of the 100~cm core permits a significant reduction in the initial fissile subsidy. Halving the starting \ce{^{235}U} enrichment from 20\% to 10\% still yields a localized \ce{^{239}Pu} breeding peak capable of driving the traveling wave, effectively shifting the primary power generation burden onto \textit{in-situ} bred fuel. 
	
	Ultimately, operating within the 50~keV soft fast spectrum provides an optimal kinetic balance. It yields a sufficient neutron excess to sustain an autonomous breed-and-burn regime, while avoiding the catastrophic structural material degradation associated with traditional hard fast spectra.


\begin{thebibliography}{99}
		
		\bibitem{Shcherbyna2024}
		M. R. Shcherbyna, K. O. Shcherbyna, V. O. Tarasov, S. I. Kosenko, and S. A. Chernezhenko, 
		``Numerical analysis of the self-sustaining traveling wave of nuclear fission propagated by epithermal neutrons in uranium dicarbide medium,'' 
		\textit{Nucl. Phys. At. Energy}, vol. 25, no. 4, pp. 357--365, Dec. 2024. 
		\url{https://doi.org/10.15407/jnpae2024.04.357}
		
		\bibitem{Tarasov2026}
		V. O. Tarasov, S. A. Chernezhenko, V. M. Vashchenko, M. R. Shcherbyna, and V. V. Lavrukhin,
		``Experimental fast channel reactor operating in the traveling wave mode of nuclear fissions with a soft fast neutron spectrum,''
		\textit{arXiv preprint arXiv:2603.28833}, 2026.
		\url{https://doi.org/10.48550/arXiv.2603.28833}
		
		\bibitem{Rusov2015_SciTech}
		V. D. Rusov, V. A. Tarasov, I. V. Sharf \textit{et al.},
		``On some fundamental peculiarities of the traveling wave reactor operation,''
		\textit{Science and Technology of Nuclear Installations}, vol. 2015, Art. no. 703069, 2015.
		\url{https://doi.org/10.1155/2015/703069}
		
		\bibitem{Rusov2015_ProgNucl}
		V. D. Rusov, V. A. Tarasov, M. V. Eingorn, S. A. Chernezhenko \textit{et al.},
		``Ultraslow wave nuclear burning of uranium-plutonium fissile medium on epithermal neutrons,''
		\textit{Progress in Nuclear Energy}, vol. 83, pp. 105--122, 2015.
		\url{https://doi.org/10.1016/j.pnucene.2015.03.007}
		
		\bibitem{ref3}
		National Nuclear Data Center (NNDC), ``Evaluated Nuclear Data File (ENDF/B-VII.1),'' Brookhaven National Laboratory. [Online]. Available: \url{https://www.nndc.bnl.gov/sigma/index.jsp?as=238&lib=endfb7.1&nsub=10}. [Accessed: Aug. 2026].
		
	\end{thebibliography}
\end{document}